\documentclass[aps,prd,onecolumn,amsmath,11pt,floatfix,nofootinbib,preprintnumbers]{revtex4-2}

\usepackage{mathrsfs}
\usepackage{amsfonts}
\usepackage{amsmath,amssymb,bm}
\usepackage{array}
\usepackage{verbatim}
\usepackage{graphicx}
\usepackage{dcolumn}
\usepackage{slashed}
\usepackage{siunitx}
\usepackage[normalem]{ulem}
\usepackage{xpatch}
\usepackage{xcolor}
\usepackage{multirow}
\usepackage{comment}
\usepackage{soul}
\usepackage{xfrac}
\usepackage[mathlines]{lineno}
\usepackage{hyperref}
\hypersetup{colorlinks, linkcolor = [rgb]{0, 0, 0.5}, citecolor = [rgb]{0, 0, 0.5}, urlcolor = [rgb]{0, 0, 0.5}}

\allowdisplaybreaks[4]

\newcommand{\eref}[1]{Eq.~(\ref{e.#1})}

\newcommand{\fref}[1]{Fig.~\ref{f.#1}}
\newcommand{\frefs}[2]{Figs.~\ref{f.#1}--\ref{f.#2}}

\newcommand{\sref}[1]{Sec.~\ref{s.#1}}
\newcommand{\tref}[1]{Table~\ref{t.#1}}

\newcommand{\ii}{\mathrm{i}}
\newcommand{\dd}{\mathrm{d}}

\begin{document}

\title{Odd azimuthal asymmetries from Coulomb--nuclear interference for exclusive \texorpdfstring{$\pi^+\pi^-$}{pi+pi-} production in ultraperipheral heavy-ion collisions}

\newcommand*{\SDU}{Key Laboratory of Particle Physics and Particle Irradiation (MOE), Institute of Frontier and Interdisciplinary Science, Shandong University, Qingdao, Shandong 266237, China}

\author{Ya-jin Zhou}\email{zhouyj@sdu.edu.cn}\affiliation{\SDU}

\begin{abstract}
We study the odd azimuthal asymmetries $2\langle\cos\phi\rangle$ and $2\langle\cos 3\phi\rangle$ in exclusive $\pi^+\pi^-$ production in ultraperipheral heavy-ion collisions. These asymmetries arise from the interference between two-photon fusion $\gamma + \gamma \to \pi^+ + \pi^-$ and coherent $\rho^0$ photoproduction. Using complex $S$- and $D$-wave helicity amplitudes extracted from a dispersive analysis together with the joint impact-parameter and transverse-momentum-dependent framework, we show that the odd harmonics provide direct access to the magnitude and phase of the two-photon amplitudes. In particular, the $\cos 3\phi$-weighted cross section isolates the helicity-two amplitude and is especially sensitive to the $f_2(1270)$ resonance. We present predictions for $\mathrm{Pb} + \mathrm{Pb}$ collisions at $\sqrt{s_{\mathrm{NN}}} = 5.36~\mathrm{TeV}$ and $\mathrm{Au} + \mathrm{Au}$ collisions at $\sqrt{s_{\mathrm{NN}}} = 200~\mathrm{GeV}$, classified by forward-neutron emission. The asymmetries display clear resonance structures in the invariant mass, opposite orderings of the three neutron classes for $\cos\phi$ and $\cos 3\phi$, and a strong enhancement at small pair transverse momentum from the destructive interference of the two photon sources.
\end{abstract}

\maketitle

\section{Introduction}
\label{s.intro}

Ultraperipheral heavy-ion collisions at the Relativistic Heavy Ion Collider (RHIC) and the Large Hadron Collider (LHC) provide a clean environment to probe photon-photon and photonuclear interactions via the coherent photon flux from relativistic nuclei, which is enhanced by a factor of $Z^2$~\cite{Bertulani:1987tz,Bertulani:2005ru,Baltz:2007kq,Klein:2016yzr,Klein:2020fmr,Shao:2022cly,Brandenburg:2025ppnp}. In recent years, rapid experimental and theoretical progress has been made in both two-photon~\cite{STAR:2018ldd,ATLAS:2018pfw,CMS:2020skx,ATLAS:2022srr,CMS:2022arf,ATLAS:2022vbe,Zha:2018tlq,Klein:2020jom} and photonuclear~\cite{STAR:2017enh,ALICE:2020ugp,ALICE:2023jgu,CMS:2023snh,ALICE:2023kgv,STAR:2023vvb,ALICE:2023tvh,ATLAS:2024mvt,LHCb:2025rho,ALICE:2024fourpi,ATLAS:2026jpsi} channels. In particular, it has been shown that these coherently emitted quasi-real photons are almost completely linearly polarized along the direction of their transverse momentum, reflecting the radial orientation of the Lorentz-contracted Coulomb field in the transverse plane~\cite{Li:2019yzy,Li:2019sin}. This intrinsic linear polarization gives rise to various azimuthal modulations in final-state particle pairs. In the Breit--Wheeler process $\gamma + \gamma \to e^+ + e^-$, the transverse-momentum-dependent (TMD) formalism predicted a sizable, impact-parameter-dependent $\cos 4\phi$ asymmetry~\cite{Li:2019yzy,Li:2019sin}, which was soon confirmed by STAR in agreement with quantum electrodynamics (QED)~\cite{STAR:2019wlg}.

In coherent vector-meson photoproduction, such as $\gamma + A \to \rho^0 + A \to \pi^+ + \pi^- + A$ and $\gamma + A \to J/\psi + A \to \ell^+ + \ell^- + A$, the linear polarization of the incoming photon is transferred to the vector meson under $s$-channel helicity conservation, generating a sizable $\cos 2\phi$ modulation in the angular distribution of the decay products~\cite{Xing:2020hwh,Zha:2020cst,Hagiwara:2021xkf,Brandenburg:2022jgr,Mantysaari:2023prg}. In exclusive $\rho^0$ production, a $\cos 4\phi$ modulation can also arise from the elliptic gluon Wigner distribution or from soft photon radiation by the final-state pions~\cite{Hagiwara:2021xkf}. The $\cos 2\phi$ modulation has been systematically measured for coherent $\rho^0$ photoproduction by STAR~\cite{STAR:2022wfe} and by ALICE as a function of impact parameter via forward neutron emission~\cite{ALICE:2024ife}, as well as recently for coherent $J/\psi$ photoproduction by STAR~\cite{STAR:2025jpsi}, with theoretical calculations achieving good overall agreement with the experimental observations. In addition, CMS~\cite{CMS:2026xnx} and STAR~\cite{STAR:2026eez} have recently observed negative second-order azimuthal modulations of leptons from photoproduced $J/\psi$ decays relative to the event plane in hadronic heavy-ion collisions.

In contrast to even harmonics arising within a single production channel, odd azimuthal asymmetries---specifically $\cos\phi$ and $\cos 3\phi$ modulations---in exclusive $\pi^+\pi^-$ production originate from the interference between the $C$-even two-photon channel $\gamma + \gamma \to \pi^+ + \pi^-$~\cite{Klusek-Gawenda:2013rtu} and the coherent photonuclear channel $\gamma + A \to \rho^0 + A \to \pi^+ + \pi^- + A$, which yields a $C$-odd $\pi^+\pi^-$ system. In an earlier study near the $\rho^0$ resonance~\cite{Hagiwara:2020juc}, we showed that this Coulomb--nuclear interference generates sizable odd asymmetries at small pair transverse momentum $q_\perp$. However, that calculation treated $\gamma + \gamma \to \pi^+ + \pi^-$ within scalar QED, neglecting final-state $\pi\pi$ rescattering and intermediate resonances, and therefore ceases to be reliable at larger dipion invariant masses $Q$. More recently, Ref.~\cite{Corey:2026} also highlighted the sensitivity of odd azimuthal harmonics above $1~\mathrm{GeV}$ to the $f_2(1270)$ resonance, noting that they can help separate spin-2 resonances produced in two-photon fusion from overlapping spin-1 vector mesons produced in photonuclear interactions, such as $\rho'(1450)$~\cite{ALICE:2024fourpi}.

To go beyond the scalar QED approximation and provide quantitative predictions across the resonance region, we follow the data-driven strategy recently applied to dipion production in collisions of polarized photons at $e^+e^-$ colliders~\cite{Jia:2024jzm} and construct a unified description of the $\cos\phi$ and $\cos 3\phi$ asymmetries across a broad invariant-mass window extending from above the threshold through the $f_0(980)$ and $f_2(1270)$ regions. Specifically, we describe the $\gamma + \gamma \to \pi^+ + \pi^-$ subprocess using the complex $S$- and $D$-wave helicity amplitudes extracted by Dai and Pennington from a dispersive coupled-channel analysis constrained by analyticity, unitarity, and two-photon scattering data~\cite{Dai:2014zta}, and supplement them with the higher partial waves ($J \ge 4$) evaluated in the Born approximation. Within the joint impact-parameter and TMD framework~\cite{Xing:2020hwh,Hagiwara:2020juc}, this approach captures both the nonperturbative resonance dynamics of the two-photon channel and the interference between the two photoproduction amplitudes at fixed impact parameter, providing a direct probe of the magnitude and phase of the $\gamma + \gamma \to \pi^+ + \pi^-$ helicity amplitudes in heavy-ion collisions.

The remainder of this paper is organized as follows. In \sref{framework}, we present the theoretical framework for two-photon fusion $\gamma + \gamma \to \pi^+ + \pi^-$, coherent photonuclear $\rho^0$ production, and their interference cross section in the helicity formalism. In \sref{num}, we present numerical predictions for the odd azimuthal asymmetries for ultraperipheral $\mathrm{Pb} + \mathrm{Pb}$ collisions at $\sqrt{s_{\mathrm{NN}}} = 5.36~\mathrm{TeV}$ and $\mathrm{Au} + \mathrm{Au}$ collisions at $\sqrt{s_{\mathrm{NN}}} = 200~\mathrm{GeV}$. Finally, we summarize our findings in \sref{summary}.

\section{Theoretical framework}
\label{s.framework}

We consider the coherent exclusive production of a charged pion pair in ultraperipheral heavy-ion collisions,
\begin{equation}
  A + B \to A + B + \pi^+(p_1) + \pi^-(p_2),
  \label{e.process}
\end{equation}
where $A$ and $B$ denote the two identical colliding nuclei moving along the $+z$ and $-z$ directions, respectively, at impact parameter $\tilde{\bm{b}}_\perp$. We denote the dipion invariant mass by $Q$, the single-pion rapidities by $y_1$ and $y_2$, and the total and relative transverse momenta by $\bm{q}_\perp = \bm{p}_{1\perp} + \bm{p}_{2\perp}$ and $\bm{P}_\perp = (\bm{p}_{1\perp} - \bm{p}_{2\perp})/2$, respectively. The azimuthal angle $\phi$ is defined as $\phi_P - \phi_q$, where $\phi_P$ and $\phi_q$ are the azimuthal angles of $\bm{P}_\perp$ and $\bm{q}_\perp$.

Because coherent nuclear interactions restrict the pair transverse momentum to the scale set by the inverse nuclear radius, $q_\perp \sim 1/R_A \ll P_\perp, Q$, the process lies in the correlation limit where the two pions emerge nearly back-to-back in the transverse plane. In this limit, both channels and their interference are formulated within a joint impact-parameter and TMD framework~\cite{Li:2019sin,Xing:2020hwh,Hagiwara:2020juc}, which we detail below.

\subsection{Two-photon fusion \texorpdfstring{$\gamma + \gamma \to \pi^+ + \pi^-$}{gamma + gamma -> pi+ + pi-}}
\label{ss.gg}

In the two-photon fusion channel $\gamma(k_1) + \gamma(k_2) \to \pi^+(p_1) + \pi^-(p_2)$, nuclei $A$ and $B$ emit quasi-real photons with four-momenta $k_1$ and $k_2$, transverse momenta $\bm{k}_{1\perp}$ and $\bm{k}_{2\perp}$ ($\bm{k}_{1\perp} + \bm{k}_{2\perp} = \bm{q}_\perp$), and longitudinal momentum fractions
\begin{equation}
  x_{1,2} = \frac{\sqrt{p_{1\perp}^2 + m_\pi^2}\,e^{\pm y_1} + \sqrt{p_{2\perp}^2 + m_\pi^2}\,e^{\pm y_2}}{\sqrt{s_{\mathrm{NN}}}}
  \simeq \frac{Q}{\sqrt{s_{\mathrm{NN}}}}\exp\!\left(\pm\frac{y_1 + y_2}{2}\right).
  \label{e.x12}
\end{equation}
In analogy to the gluon TMD distributions in quantum chromodynamics~\cite{Mulders:2000sh}, the photon TMDs of nucleus $A$ are defined by~\cite{Li:2019yzy}
\begin{align}
  &\left.\int\frac{\dd\xi^-\,\dd^2\bm{\xi}_\perp}{P^+(2\pi)^3}\,
  e^{\ii k\cdot\xi}\langle A|F_+^\mu(0)F_+^\nu(\xi)|A\rangle\right|_{\xi^+=0}
  = \frac{\delta_\perp^{\mu\nu}}{2}\,x f_1(x, k_\perp^2)
  + \left(\frac{k_\perp^\mu k_\perp^\nu}{k_\perp^2} - \frac{\delta_\perp^{\mu\nu}}{2}\right)
  x h_1^\perp(x, k_\perp^2),
  \label{e.photon-tmd-op}
\end{align}
where $f_1$ and $h_1^\perp$ are the unpolarized and linearly polarized photon TMD distributions, $F_+^\mu$ is the electromagnetic field-strength tensor, and $\delta_\perp^{\mu\nu}$ is the transverse metric tensor. Here we employ light-cone coordinates $v^\mu = (v^+, \bm{v}_\perp, v^-)$ with $v^\pm = (v^0 \pm v^3)/\sqrt{2}$, $P^+$ is the longitudinal momentum per nucleon of nucleus $A$, and $x = k^+/P^+$ is the longitudinal momentum fraction carried by the photon; an analogous definition applies to nucleus $B$ with $+$ and $-$ interchanged.

In the equivalent photon approximation, the coherent nuclear photons are completely linearly polarized along $\hat{\bm{k}} = \bm{k}_\perp / k_\perp$, so that $x f_1(x, k_\perp^2) = x h_1^\perp(x, k_\perp^2) = |\mathcal{F}(x, k_\perp)|^2$ and \eref{photon-tmd-op} reduces to $\hat{k}^\mu \hat{k}^\nu |\mathcal{F}(x, k_\perp)|^2$, with the distribution amplitude~\cite{Bertulani:1987tz,Vidovic:1992ik,Hencken:1994my,Baur:1998ay}
\begin{equation}
  \mathcal{F}(x, k_\perp) = \frac{Z\sqrt{\alpha_{\mathrm{em}}}}{\pi}\,
  \frac{k_\perp F_{\mathrm{ch}}(k_\perp^2 + x^2 m_p^2)}{k_\perp^2 + x^2 m_p^2},
  \label{e.photon-amp}
\end{equation}
where $Z$ is the nuclear charge number, $m_p$ is the proton mass, and $F_{\mathrm{ch}}$ is the nuclear charge form factor normalized to $F_{\mathrm{ch}}(0) = 1$. At impact parameter $\tilde{\bm{b}}_\perp$, the photon transverse momenta $\bm{k}_\perp$ and $\bm{k}'_\perp$ in the amplitude and its conjugate differ~\cite{Vidovic:1992ik,Hencken:1994my}, and the corresponding correlator factorizes into $\hat{k}^\mu \hat{k}'^\nu \mathcal{F}(x, k_\perp)\mathcal{F}(x, k'_\perp)$~\cite{Li:2019sin}.

To connect the linearly polarized photons emitted by the nuclei with the helicity amplitudes of the $\gamma + \gamma \to \pi^+ + \pi^-$ subprocess, we introduce the circular polarization vectors for quasi-real photons moving along $+z$ ($a = 1$) and $-z$ ($a = 2$) with helicities $\lambda = \pm 1$ in the Jacob--Wick second-particle phase convention~\cite{Jacob:1959at},
\begin{equation}
  \epsilon_1^\mu(\lambda) = \frac{1}{\sqrt{2}}(0, -\lambda, -\ii, 0), \qquad
  \epsilon_2^\mu(\lambda) = \epsilon_1^\mu(-\lambda) = \frac{1}{\sqrt{2}}(0, +\lambda, -\ii, 0),
  \label{e.polar}
\end{equation}
so that the total angular-momentum projection of the two-photon system along the $+z$ axis is $J_z = \lambda_1 - \lambda_2$. Expressing the linear polarization vector $\hat{k}_a^\mu = (0, \cos\varphi_a, \sin\varphi_a, 0)$ along each photon's transverse momentum direction ($\varphi_a = \arg\bm{k}_{a\perp}$) in the helicity basis~\eqref{e.polar} yields
\begin{equation}
  \hat{k}_1^\mu = \sum_{\lambda = \pm 1} \left(-\frac{\lambda}{\sqrt{2}} e^{-\ii\lambda\varphi_1}\right)\epsilon_1^\mu(\lambda), \qquad
  \hat{k}_2^\mu = \sum_{\lambda = \pm 1} \left(+\frac{\lambda}{\sqrt{2}} e^{+\ii\lambda\varphi_2}\right)\epsilon_2^\mu(\lambda),
  \label{e.khat-decomp}
\end{equation}
which reproduces the rank-2 polarization tensor decomposition of Ref.~\cite{Jia:2024jzm},
\begin{subequations}
\label{e.tensor-decomp}
\begin{align}
  \delta_\perp^{\mu\nu}
  &= \epsilon_a^\mu(+)\epsilon_a^{*\nu}(+) + \epsilon_a^\mu(-)\epsilon_a^{*\nu}(-),
  \\
  \delta_\perp^{\mu\nu} - 2\frac{k_{a\perp}^\mu k_{a\perp}^\nu}{k_{a\perp}^2}
  &= e^{(-1)^a 2\ii\varphi_a}\epsilon_a^\mu(+)\epsilon_a^{*\nu}(-)
  + e^{-(-1)^a 2\ii\varphi_a}\epsilon_a^\mu(-)\epsilon_a^{*\nu}(+).
\end{align}
\end{subequations}

Turning to the hard subprocess $\gamma(\lambda_1) + \gamma(\lambda_2) \to \pi^+ + \pi^-$, we denote by $\mathcal{M}_{\lambda_1\lambda_2}(Q, \theta)$ the helicity amplitude in the reference scattering plane $\phi_P = 0$, where $\theta$ is the $\pi^+$ polar angle in the dipion rest frame. Rotational invariance around the $z$ axis introduces the azimuthal phase factor $e^{\ii(\lambda_1 - \lambda_2)\phi_P}$, while parity conservation relates amplitudes with opposite helicities,
\begin{equation}
  \mathcal{M}_{--} = \mathcal{M}_{++}, \qquad \mathcal{M}_{-+} = \mathcal{M}_{+-}.
  \label{e.pc}
\end{equation}
Thus only two independent complex amplitudes enter: the helicity-zero ($J_z = 0$) amplitude $\mathcal{M}_{++}(Q,\theta)$ and the helicity-two ($|J_z| = 2$) amplitude $\mathcal{M}_{+-}(Q,\theta)$. In the invariant-mass region below $1.5~\mathrm{GeV}$, final-state $\pi\pi$ interactions and intermediate scalar and tensor resonances---most notably the $f_0(500)$, $f_0(980)$, and $f_2(1270)$---dominate the $S$ and $D$ partial waves. We describe these low partial waves using the complex $S$- and $D$-wave amplitudes extracted by Dai and Pennington from a global coupled-channel dispersive analysis constrained by analyticity, unitarity, and two-photon scattering data~\cite{Dai:2014zta}~(for other dispersive analyses of $\gamma + \gamma \to \pi + \pi$, see, e.g., Refs.~\cite{Garcia-Martin:2010kyn,Hoferichter:2011wk,Danilkin:2018qfn}). Explicitly, the $S$- and $D$-wave contributions take the form
\begin{align}
  \mathcal{M}_{++}(Q, \theta) &= 8\pi\alpha_{\mathrm{em}}\!\left[F_{00}(Q) + \frac{\sqrt{5}}{2}(3\cos^2\theta - 1)F_{20}(Q)\right],
  \label{e.hSD-pp}\\
  \mathcal{M}_{+-}(Q, \theta) &= 8\pi\alpha_{\mathrm{em}}\sqrt{\frac{15}{8}}\,\sin^2\theta\,F_{22}(Q),
  \label{e.hSD-pm}
\end{align}
where the charged-pion combinations are formed from the $I = 0$ and $I = 2$ isospin partial waves according to $F_{Jm}(Q) = -\sqrt{2/3}\,F_{Jm}^{I=0}(Q) - \sqrt{1/3}\,F_{Jm}^{I=2}(Q)$. The full helicity amplitudes $\mathcal{M}_{\lambda_1\lambda_2}(Q, \theta)$ are obtained by supplementing these $S$- and $D$-wave contributions with the higher partial waves ($J \ge 4$) in the scalar QED Born approximation, following Appendix~A of Ref.~\cite{Dai:2014zta}.

After summing over the photon helicities, the two-photon amplitude takes the form
\begin{align}
  &\int\frac{\dd^2\bm{k}_{1\perp}}{(2\pi)^2}\,
  e^{-\ii\tilde{\bm{b}}_\perp\cdot\bm{k}_{1\perp}}\,
  \mathcal{F}(x_1, k_{1\perp})\mathcal{F}(x_2, k_{2\perp})
  \nonumber\\
  &\quad\times\Big[-\mathcal{M}_{++}(Q, \theta)\cos(\varphi_1 - \varphi_2)
  + \mathcal{M}_{+-}(Q, \theta)\cos(\varphi_1 + \varphi_2 - 2\phi_P)\Big],
  \label{e.Tgg}
\end{align}
where $\bm{k}_{2\perp} = \bm{q}_\perp - \bm{k}_{1\perp}$. Then we can express the differential cross section for the $\gamma + \gamma \to \pi^+ + \pi^-$ process as
\begin{align}
  &\frac{\dd\sigma_{\gamma\gamma}}{\dd^2\bm{p}_{1\perp}\,\dd^2\bm{p}_{2\perp}\,\dd y_1\,\dd y_2\,\dd^2\tilde{\bm{b}}_\perp}
  = \frac{1}{4Q^4(2\pi)^4}
  \int\dd^2\bm{k}_{1\perp}\,\dd^2\bm{k}'_{1\perp}\,
  e^{\ii\tilde{\bm{b}}_\perp\cdot(\bm{k}'_{1\perp} - \bm{k}_{1\perp})}
  \nonumber\\
  &\qquad\times\mathcal{F}(x_1, k_{1\perp})\mathcal{F}(x_2, k_{2\perp})\,
  \mathcal{F}(x_1, k'_{1\perp})\mathcal{F}(x_2, k'_{2\perp})
  \nonumber\\
  &\qquad\times\Big[
  |\mathcal{M}_{++}(Q, \theta)|^2
  \cos(\varphi_1 - \varphi_2)\cos(\varphi'_1 - \varphi'_2)
  \nonumber\\
  &\qquad\quad
  + |\mathcal{M}_{+-}(Q, \theta)|^2
  \cos(\varphi_1 + \varphi_2 - 2\phi_P)
  \cos(\varphi'_1 + \varphi'_2 - 2\phi_P)
  \nonumber\\
  &\qquad\quad
  - \mathcal{M}_{++}(Q, \theta)\mathcal{M}_{+-}^*(Q, \theta)
  \cos(\varphi_1 - \varphi_2)
  \cos(\varphi'_1 + \varphi'_2 - 2\phi_P)
  \nonumber\\
  &\qquad\quad
  - \mathcal{M}_{+-}(Q, \theta)\mathcal{M}_{++}^*(Q, \theta)
  \cos(\varphi_1 + \varphi_2 - 2\phi_P)
  \cos(\varphi'_1 - \varphi'_2)
  \Big],
  \label{e.ggfull}
\end{align}
where $\bm{k}'_{2\perp} = \bm{q}_\perp - \bm{k}'_{1\perp}$ and $\varphi'_a = \arg\bm{k}'_{a\perp}$. As expected from the charge-conjugation invariance of the two-photon process, \eref{ggfull} contains only even harmonics ($\cos 2\phi$ and $\cos 4\phi$) in the azimuthal angle $\phi$.

\subsection{Photonuclear \texorpdfstring{$\rho^0$}{rho0} production}
\label{ss.rho}

In the photonuclear channel $\gamma + A \to \rho^0 + A \to \pi^+ + \pi^- + A$, a quasi-real photon emitted by one nucleus fluctuates into a $q\bar{q}$ color dipole of transverse size $\bm{r}_\perp$, scatters coherently off the other nucleus with transverse momentum transfer $\bm{\Delta}_\perp$ and gluon longitudinal momentum fraction $x_g$, and subsequently forms a $\rho^0$ meson~\cite{Ryskin:1992ui,Brodsky:1994kf,Nemchik:1996cw,Kowalski:2003hm,Kowalski:2006hc}. Here $x_g = x_2$ ($x_g = x_1$) for an incoming photon moving along $+z$ ($-z$), labeled by $a = 1$ ($a = 2$). Under $s$-channel helicity conservation, the coherent $\gamma + A \to \rho^0 + A$ amplitude for photon helicity $\lambda = \pm 1$ is
\begin{equation}
  \ii\,\mathcal{A}_{\mathrm{co}}(x_g, \bm{\Delta}_\perp)\,
  \epsilon_1^*(m)\cdot\epsilon_a(\lambda),
  \label{e.rho-prod}
\end{equation}
where $\epsilon_1^\mu(m)$ ($m = \pm 1$) also serves as the polarization vector of the $\rho^0$ meson quantized along the $+z$ axis, and the amplitude for coherent \(\rho^0\) photoproduction is given by~\cite{Kowalski:2003hm,Kowalski:2006hc}
\begin{equation}
  \mathcal{A}_{\mathrm{co}}(x_g, \bm{\Delta}_\perp)
  = \int\dd^2\bm{b}_\perp\,e^{-\ii\bm{\Delta}_\perp\cdot\bm{b}_\perp}
  \int\frac{\dd^2\bm{r}_\perp}{4\pi}\,N(\bm{r}_\perp, \bm{b}_\perp)\,[\Phi^* K](r_\perp).
  \label{e.Aco}
\end{equation}
Here $\bm{b}_\perp$ is the dipole impact parameter relative to the target nucleus center, $N(\bm{r}_\perp, \bm{b}_\perp)$ is the dipole-nucleus scattering amplitude at $x_g$, and $[\Phi^* K](r_\perp)$ denotes the overlap between the photon and $\rho^0$ light-cone wave functions integrated over the quark longitudinal momentum fraction. In the purely absorptive approximation, $\mathcal{A}_{\mathrm{co}}$ is real, with the overall absorptive phase $\ii$ factored out explicitly in \eref{rho-prod}.

The intermediate $\rho^0$ meson propagates with the Breit--Wigner factor
\begin{equation}
  B_\rho(Q) = \frac{1}{Q^2 - M_\rho^2 + \ii M_\rho\Gamma_0},
  \label{e.BW}
\end{equation}
and decays into $\pi^+\pi^-$ through the $P$-wave vertex
\begin{equation}
  \frac{1}{2} f_{\rho\pi\pi}\,\epsilon_1(m)\cdot(p_1 - p_2)
  = \frac{m}{\sqrt{2}}\,f_{\rho\pi\pi} P_\perp e^{\ii m\phi_P},
  \label{e.rho-decay}
\end{equation}
where $M_\rho$ and $\Gamma_0$ are the mass and width of the $\rho^0$ meson and $f_{\rho\pi\pi}$ is the $\rho\pi\pi$ coupling constant.

Because either nucleus can serve as the photon emitter while the other acts as the hadronic target, the amplitudes for the two cases add coherently at impact parameter $\tilde{\bm{b}}_\perp$: when nucleus $A$ emits the photon, the photon carries $(x_1, \bm{k}_{1\perp})$ and the target transfers $(x_2, \bm{k}_{2\perp})$, whereas when nucleus $B$ emits the photon, the photon carries $(x_2, \bm{k}_{2\perp})$ and the target transfers $(x_1, \bm{k}_{1\perp})$, with $\bm{k}_{2\perp} = \bm{q}_\perp - \bm{k}_{1\perp}$ in both cases. Using $\epsilon_1^*(m)\cdot\epsilon_1(\lambda) = -\delta_{m,\lambda}$ and $\epsilon_1^*(m)\cdot\epsilon_2(\lambda) = -\delta_{m,-\lambda}$,
we can obtain the coherent photonuclear amplitude at $\tilde{\bm{b}}_\perp$,
\begin{align}
  &\ii\,f_{\rho\pi\pi} P_\perp B_\rho(Q)
  \int\frac{\dd^2\bm{k}_{1\perp}}{(2\pi)^2}\,
  e^{-\ii\tilde{\bm{b}}_\perp\cdot\bm{k}_{1\perp}}
  \Big[\mathcal{F}(x_1, k_{1\perp})\mathcal{A}_{\mathrm{co}}(x_2, \bm{k}_{2\perp})\cos(\varphi_1 - \phi_P)
  \nonumber\\
  &\hspace{57mm}
  + \mathcal{F}(x_2, k_{2\perp})\mathcal{A}_{\mathrm{co}}(x_1, \bm{k}_{1\perp})\cos(\varphi_2 - \phi_P)\Big].
  \label{e.Trho}
\end{align}
Then we can write down the differential cross section for coherent $\rho^0$ photoproduction followed by its decay into $\pi^+\pi^-$,
\begin{align}
  &\frac{\dd\sigma_{\rho\to\pi^+\pi^-}}{\dd^2\bm{p}_{1\perp}\,\dd^2\bm{p}_{2\perp}\,\dd y_1\,\dd y_2\,\dd^2\tilde{\bm{b}}_\perp}
  = \frac{f_{\rho\pi\pi}^2 P_\perp^2 |B_\rho(Q)|^2}{2(2\pi)^7}
  \int\dd^2\bm{k}_{1\perp}\,\dd^2\bm{k}'_{1\perp}\,
  e^{\ii\tilde{\bm{b}}_\perp\cdot(\bm{k}'_{1\perp} - \bm{k}_{1\perp})}
  \nonumber\\
  &\quad\times\Big[\mathcal{F}(x_1, k_{1\perp})\mathcal{A}_{\mathrm{co}}(x_2, \bm{k}_{2\perp})\cos(\varphi_1 - \phi_P)
  + \mathcal{F}(x_2, k_{2\perp})\mathcal{A}_{\mathrm{co}}(x_1, \bm{k}_{1\perp})\cos(\varphi_2 - \phi_P)\Big]
  \nonumber\\
  &\quad\times\Big[\mathcal{F}(x_1, k'_{1\perp})\mathcal{A}_{\mathrm{co}}^*(x_2, \bm{k}'_{2\perp})\cos(\varphi'_1 - \phi_P)
  + \mathcal{F}(x_2, k'_{2\perp})\mathcal{A}_{\mathrm{co}}^*(x_1, \bm{k}'_{1\perp})\cos(\varphi'_2 - \phi_P)\Big].
  \label{e.rhofull}
\end{align}
Here the $\phi_P$ dependence generates a $\cos 2\phi$ azimuthal modulation, while the cross terms between the two photon sources induce strong destructive interference at very small $q_\perp$~\cite{Klein:1999gv,STAR:2008llz}, where $\bm{k}_{2\perp} \simeq -\bm{k}_{1\perp}$ and hence $\cos(\varphi_2 - \phi_P) \simeq -\cos(\varphi_1 - \phi_P)$.

\subsection{Interference cross section}
\label{ss.int}

Because the two-photon fusion and coherent photonuclear channels produce the same $\pi^+\pi^-$ final state, their amplitudes add coherently at impact parameter $\tilde{\bm{b}}_\perp$.
Expanding the squared modulus gives the individual contributions from the two channels together with the interference contribution,
\begin{align}
  &\frac{\dd\sigma_{\mathrm{int}}}{\dd^2\bm{p}_{1\perp}\,\dd^2\bm{p}_{2\perp}\,\dd y_1\,\dd y_2\,\dd^2\tilde{\bm{b}}_\perp}
  = \frac{f_{\rho\pi\pi} P_\perp}{Q^2 (2\pi)^4 \sqrt{2(2\pi)^3}}\,
  \operatorname{Re}\int\dd^2\bm{k}_{1\perp}\,\dd^2\bm{k}'_{1\perp}\,
  e^{\ii\tilde{\bm{b}}_\perp\cdot(\bm{k}'_{1\perp} - \bm{k}_{1\perp})}\,\big[-\ii B_\rho^*(Q)\big]
  \nonumber\\
  &\quad\times \mathcal{F}(x_1, k_{1\perp})\mathcal{F}(x_2, k_{2\perp})
  \Big[-\mathcal{M}_{++}(Q, \theta)\cos(\varphi_1 - \varphi_2)
  + \mathcal{M}_{+-}(Q, \theta)\cos(\varphi_1 + \varphi_2 - 2\phi_P)\Big]
  \nonumber\\
  &\quad\times\Big[\mathcal{F}(x_1, k'_{1\perp})\mathcal{A}_{\mathrm{co}}^*(x_2, \bm{k}'_{2\perp})\cos(\varphi'_1 - \phi_P)
  + \mathcal{F}(x_2, k'_{2\perp})\mathcal{A}_{\mathrm{co}}^*(x_1, \bm{k}'_{1\perp})\cos(\varphi'_2 - \phi_P)\Big].
  \label{e.intfull}
\end{align}

Under the purely absorptive approximation for $\mathcal{A}_{\mathrm{co}}$, after averaging over the orientation of $\tilde{\bm{b}}_\perp$, the complex amplitudes in \eref{intfull} enter solely through
\begin{equation}
  \operatorname{Re}\!\left[-\ii B_\rho^*(Q)\,\mathcal{M}_{\lambda_1\lambda_2}(Q, \theta)\right]
  = \frac{M_\rho\Gamma_0\,\operatorname{Re} \mathcal{M}_{\lambda_1\lambda_2}(Q, \theta)
    + (Q^2 - M_\rho^2)\,\operatorname{Im} \mathcal{M}_{\lambda_1\lambda_2}(Q, \theta)}
    {(Q^2 - M_\rho^2)^2 + M_\rho^2\Gamma_0^2},
  \label{e.re-im}
\end{equation}
for $(\lambda_1, \lambda_2) = (+,+)$ and $(+,-)$. At $Q = M_\rho$, the interference is sensitive exclusively to $\operatorname{Re} \mathcal{M}_{\lambda_1\lambda_2}$. Away from the peak, $\operatorname{Im} \mathcal{M}_{\lambda_1\lambda_2}$ enters with weight $(Q^2 - M_\rho^2)$, which flips sign across $Q = M_\rho$ and becomes increasingly important at higher invariant masses, particularly in the $f_0(980)$ and $f_2(1270)$ resonance regions where the two-photon amplitudes exhibit rapid phase variations.

The azimuthal harmonic structure of \eref{intfull} follows directly from the helicity projections in \eref{Tgg} and \eref{Trho}. The $C$-even two-photon amplitude carries angular-momentum projection $J_z = \lambda_1 - \lambda_2 = 0, \pm 2$ along the $+z$ axis (phase $e^{\ii J_z\phi_P}$), whereas the $C$-odd photonuclear $\rho^0$ amplitude carries $m = \pm 1$ (conjugate phase $e^{-\ii m\phi_P}$). Their interference therefore carries phases $e^{\ii(J_z - m)\phi_P}$ and generates only odd azimuthal harmonics $n = |J_z - m| = 1, 3$, as summarized in \tref{harmonics}. In particular, the $\cos 3\phi$ modulation isolates the helicity-two amplitude $\mathcal{M}_{+-}$ in the numerator of $2\langle\cos 3\phi\rangle$ and thus provides a direct probe of the $f_2(1270)$ resonance in the $D$ wave.

\begin{table}[tbp]
  \centering
  \caption{Helicity selection rules for the odd azimuthal harmonics. In the last two rows, the upper and lower signs are correlated.}
  \label{t.harmonics}
  \begin{ruledtabular}
  \begin{tabular}{cccc}
    Two-photon amplitude & $J_z$ & $m$ & Azimuthal harmonic \\
    \hline
    $\mathcal{M}_{++}\ (= \mathcal{M}_{--})$ & $0$ & $\pm 1$ & $\cos\phi$ \\
    $\mathcal{M}_{+-}\ (= \mathcal{M}_{-+})$ & $\pm 2$ & $\pm 1$ & $\cos\phi$ \\
    $\mathcal{M}_{+-}\ (= \mathcal{M}_{-+})$ & $\pm 2$ & $\mp 1$ & $\cos 3\phi$ \\
  \end{tabular}
  \end{ruledtabular}
\end{table}

Moreover, under $\pi^+ \leftrightarrow \pi^-$ exchange ($\bm{P}_\perp \to -\bm{P}_\perp$, or $\phi \to \phi + \pi$), the interference term changes sign and therefore vanishes upon uniform integration over the full azimuthal angle $\phi$. The azimuthally integrated cross section is thus simply the sum of the cross sections for the two channels, $\dd\sigma_{\gamma\gamma} + \dd\sigma_{\rho\to\pi^+\pi^-}$. To quantify the odd azimuthal asymmetries in a given kinematic region and event class, we define the harmonic coefficients
\begin{equation}
  2\langle\cos(n\phi)\rangle
  = \frac{2\int \cos(n\phi)\,\dd\sigma_{\mathrm{int}}}
    {\int \left(\dd\sigma_{\gamma\gamma} + \dd\sigma_{\rho\to\pi^+\pi^-}\right)},
  \qquad n = 1, 3,
  \label{e.odd-moments}
\end{equation}
which correspond to the $n$th Fourier coefficients of the normalized azimuthal distribution, with the integrals taken over the selected phase space and impact-parameter range weighted by the relevant nuclear-breakup probability specified in \sref{num}.

\section{Numerical results and discussion}
\label{s.num}

\subsection{Numerical setup and kinematic selections}
\label{ss.setup}

Before presenting our numerical predictions, we specify all remaining model inputs and parameters entering the calculation. Following Refs.~\cite{Mueller:1989st,Kowalski:2003hm,Lappi:2010dd}, the impact-parameter-dependent dipole-nucleus scattering amplitude in \eref{Aco} is parameterized as
\begin{equation}
  N(\bm{r}_\perp, \bm{b}_\perp)
  = 1 - \exp\!\left[-2\pi B_p A\,T_A(b_\perp)\,\mathcal{N}(r_\perp)\right],
  \label{e.NA}
\end{equation}
where $B_p = 4~\mathrm{GeV}^{-2}$, and $A = 208$ ($Z = 82$) for lead nuclei and $A = 197$ ($Z = 79$) for gold nuclei. The nuclear thickness function $T_A(b_\perp) = \int_{-\infty}^{\infty}\dd z\,\rho_A(\sqrt{b_\perp^2 + z^2})$ is normalized to $\int\dd^2\bm{b}_\perp\,T_A(b_\perp) = 1$ and evaluated from the Woods--Saxon nuclear density $\rho_A(r) = \rho_0 / \{1 + \exp[(r - R_{\mathrm{WS}})/d]\}$, with radius $R_{\mathrm{WS}} = 6.68~\mathrm{fm}$ and skin depth $d = 0.546~\mathrm{fm}$ for $\mathrm{Pb}$, and $R_{\mathrm{WS}} = 6.4~\mathrm{fm}$ and $d = 0.535~\mathrm{fm}$ for $\mathrm{Au}$. For the dipole-nucleon scattering amplitude $\mathcal{N}(r_\perp)$, we adopt the Golec-Biernat--W\"usthoff (GBW) model,
\begin{equation}
  \mathcal{N}(r_\perp) = 1 - \exp\!\left[-\frac{Q_s^2(x_g) r_\perp^2}{4}\right],
  \qquad
  Q_s^2(x_g) = \left(\frac{x_0}{x_g}\right)^{\lambda_{\mathrm{GBW}}}\,\mathrm{GeV}^2,
  \label{e.GBW}
\end{equation}
with $x_0 = 3 \times 10^{-4}$ and $\lambda_{\mathrm{GBW}} = 0.29$~\cite{Golec-Biernat:1998zce,Golec-Biernat:1999qor}.

The overlap between the photon and $\rho^0$ light-cone wave functions in \eref{Aco} takes the explicit form~\cite{Kowalski:2006hc,Kowalski:2003hm}
\begin{equation}
  [\Phi^* K](r_\perp)
  = \frac{N_c e e_q}{\pi}\int_0^1 \dd z\,\Bigg\{m_q^2\Phi^*(r_\perp, z)K_0(m_q r_\perp)
  + \left[z^2 + (1 - z)^2\right]\frac{\partial\Phi^*(r_\perp, z)}{\partial r_\perp}
  \frac{\partial K_0(m_q r_\perp)}{\partial r_\perp}\Bigg\},
  \label{e.PhiK}
\end{equation}
where $N_c = 3$, $e = \sqrt{4\pi\alpha_{\mathrm{em}}}$, $e_q = 1/\sqrt{2}$ is the effective quark electric charge for the $\rho^0$ meson, $m_q = 0.14~\mathrm{GeV}$ is the light quark mass, and $K_0$ is the modified Bessel function of the second kind. In the numerical evaluation of $\mathcal{A}_{\mathrm{co}}(x_g, \bm{\Delta}_\perp)$, the non-forward phase factor $e^{\ii(z - 1/2)\bm{\Delta}_\perp\cdot\bm{r}_\perp}$~\cite{Bartels:2003yj,Hatta:2017cte} is also included inside the $z$ integral of \eref{PhiK}. For the scalar part of the $\rho^0$ wave function, we employ the ``Gaus-LC'' parameterization~\cite{Kowalski:2003hm,Kowalski:2006hc},
\begin{equation}
  \Phi(r_\perp, z) = \beta\,z(1 - z)\exp\!\left(-\frac{r_\perp^2}{2 R_\perp^2}\right),
  \label{e.GausLC}
\end{equation}
with $\beta = 4.47$ and $R_\perp^2 = 21.9~\mathrm{GeV}^{-2}$. For the $\rho^0$ Breit--Wigner propagator and $P$-wave decay vertex, we take $M_\rho = 0.776~\mathrm{GeV}$, $\Gamma_0 = 0.156~\mathrm{GeV}$, and $f_{\rho\pi\pi} = 12.24$~\cite{Hagiwara:2020juc}. We use $m_\pi = 0.14~\mathrm{GeV}$ for the pion mass.

For the nuclear charge form factor $F_{\mathrm{ch}}$ in \eref{photon-amp}, we evaluate the Fourier transform of the same Woods--Saxon distribution,
\begin{equation}
  F_{\mathrm{ch}}(\bm{k}^2)
  = \int\dd^3\bm{r}\,e^{\ii\bm{k}\cdot\bm{r}}\,\rho_A(r),
  \label{e.Fch}
\end{equation}
which satisfies $F_{\mathrm{ch}}(0) = 1$ with $\int\dd^3\bm{r}\,\rho_A(r) = 1$.

We perform numerical calculations for ultraperipheral $\mathrm{Pb} + \mathrm{Pb}$ collisions at $\sqrt{s_{\mathrm{NN}}} = 5.36~\mathrm{TeV}$ and $\mathrm{Au} + \mathrm{Au}$ collisions at $\sqrt{s_{\mathrm{NN}}} = 200~\mathrm{GeV}$. The overlap of the two nuclei is excluded by restricting the impact parameter to $\tilde{b}_\perp > 2 R_{\mathrm{WS}}$. To classify events according to forward neutrons detected in zero-degree calorimeters following Coulomb excitation of the nuclei, the impact-parameter integral is weighted by the corresponding nuclear-breakup probabilities for the $0n0n$, $Xn0n + 0nXn$, and $XnXn$ classes, constructed from independent dissociation of the two nuclei with $P_{Xn}(\tilde{b}_\perp) = 1 - \exp[-P_{1n}(\tilde{b}_\perp)]$. Following Ref.~\cite{Baur:1998ay}, we take
\begin{equation}
  P_{1n}(\tilde{b}_\perp)
  = \frac{S}{\tilde{b}_\perp^2},
  \qquad
  S = 5.45 \times 10^{-5}\,
  \frac{Z^3 (A - Z)}{A^{2/3}}~\mathrm{fm}^2,
  \label{e.P1n}
\end{equation}
which yields $S = (9.68~\mathrm{fm})^2$ for $\mathrm{Au} + \mathrm{Au}$ at RHIC. For $\mathrm{Pb} + \mathrm{Pb}$ at the LHC, we instead adopt $S = (17.4~\mathrm{fm})^2$ from Ref.~\cite{Baltz:1997di}, which also includes quasideuteron absorption and nucleon excitations.

In the two-photon channel, the $S$- and $D$-wave amplitudes extracted in Ref.~\cite{Dai:2014zta} are constrained by measurements of $\gamma + \gamma \to \pi^+ + \pi^-$ from Belle~\cite{Mori:2007bu} and Mark~II~\cite{Boyer:1990vu} over the angular range $|\cos\theta| < 0.6$. Throughout all numerical results below, we impose the kinematic cuts: $|y_1|, |y_2| < 0.545$, $P_\perp > 0.20~\mathrm{GeV}$, and $q_\perp < 0.10~\mathrm{GeV}$ across the invariant-mass window $0.50 \le Q \le 1.50~\mathrm{GeV}$. These kinematic cuts ensure $|\cos\theta| < 0.573 < 0.6$ over the entire mass range $0.50 \le Q \le 1.50~\mathrm{GeV}$, keeping the two-photon amplitudes strictly within the angular range covered by the experimental data.

\subsection{Numerical results}
\label{ss.results}

\begin{figure}[tbp]
  \centering
  \includegraphics[width=0.48\linewidth]{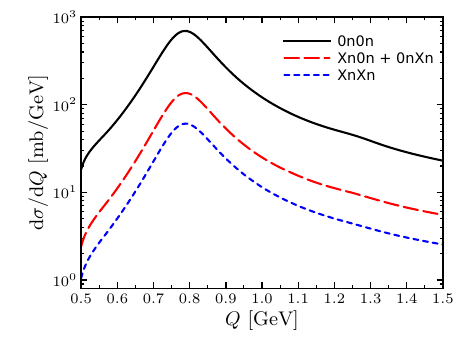}\hfill
  \includegraphics[width=0.48\linewidth]{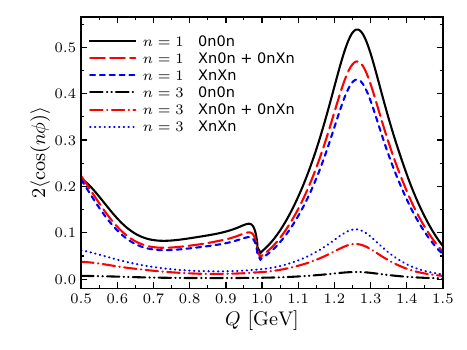}
  \caption{Invariant-mass dependence of the differential cross section $\dd\sigma/\dd Q$ (left) and the odd azimuthal asymmetries $2\langle\cos\phi\rangle$ and $2\langle\cos 3\phi\rangle$ (right) for exclusive $\pi^+\pi^-$ production in ultraperipheral $\mathrm{Pb} + \mathrm{Pb}$ collisions at $\sqrt{s_{\mathrm{NN}}} = 5.36~\mathrm{TeV}$, integrated over $0 < q_\perp < 0.10~\mathrm{GeV}$ with $|y_1|, |y_2| < 0.545$ and $P_\perp > 0.20~\mathrm{GeV}$.}
  \label{f.mass}
\end{figure}

With the inputs and cuts of Sec.~\ref{ss.setup}, we first present results for ultraperipheral $\mathrm{Pb} + \mathrm{Pb}$ collisions at $\sqrt{s_{\mathrm{NN}}} = 5.36~\mathrm{TeV}$. Figure~\ref{f.mass} displays the invariant-mass dependence of the differential cross section $\dd\sigma/\dd Q$ (left) and the odd azimuthal asymmetries $2\langle\cos\phi\rangle$ and $2\langle\cos 3\phi\rangle$ (right), integrated over $0 < q_\perp < 0.10~\mathrm{GeV}$ for the three forward-neutron classes. The mass spectrum $\dd\sigma/\dd Q$ is dominated by the coherent $\rho^0$ peak around $Q \simeq 0.79~\mathrm{GeV}$ (shifted slightly above $M_\rho$ by phase space and the $P$-wave decay vertex), reaching peak values of about $695~\mathrm{mb/GeV}$ ($0n0n$), $136~\mathrm{mb/GeV}$ ($Xn0n + 0nXn$), and $61~\mathrm{mb/GeV}$ ($XnXn$), with the hierarchy $0n0n > Xn0n + 0nXn > XnXn$ reflecting a wider range of impact parameters for events without Coulomb dissociation. Above $1~\mathrm{GeV}$, the cross section follows the high-mass tail of the $\rho^0$ resonance, with a mild shoulder near $1.26~\mathrm{GeV}$ from the $f_2(1270)$ resonance, where the two-photon channel accounts for about $10\%$ of the total $0n0n$ cross section.

In contrast to the relatively smooth invariant-mass spectrum, the odd azimuthal asymmetries in the right panel of \fref{mass} exhibit pronounced structures across $0.50 \le Q \le 1.50~\mathrm{GeV}$ that directly reflect the resonance structure of both production channels. Starting from a sizable value near $Q = 0.50~\mathrm{GeV}$, where the two-photon $S$-wave continuum is comparable to the low-mass $\rho^0$ tail, $2\langle\cos\phi\rangle$ falls to roughly $0.07$--$0.09$ at the $\rho^0$ peak, while $2\langle\cos 3\phi\rangle$ stays at or below $0.02$. Around $Q \simeq 1.0~\mathrm{GeV}$, the narrow scalar $f_0(980)$ resonance and its coupling to the $K\bar{K}$ channel near threshold in $\mathcal{M}_{++}$ produce a sharp dip solely in $2\langle\cos\phi\rangle$; consistent with \tref{harmonics}, no corresponding dip appears in $2\langle\cos 3\phi\rangle$ because $\mathcal{M}_{++}$ does not contribute to the third harmonic. Near the tensor resonance $f_2(1270)$ ($Q \simeq 1.26~\mathrm{GeV}$), the enhanced complex $D$-wave amplitude interfering with the $\rho^0$ tail drives a clear peak in both harmonics, with $2\langle\cos\phi\rangle$ reaching up to $0.54$ in the $0n0n$ class and $2\langle\cos 3\phi\rangle$ reaching $0.11$ in the $XnXn$ class. Notably, the ordering across forward-neutron classes is reversed between the two harmonics: $2\langle\cos\phi\rangle$ follows $0n0n > Xn0n + 0nXn > XnXn$ because the two-photon cross section falls more slowly with impact parameter than coherent $\rho^0$ photoproduction, whereas $2\langle\cos 3\phi\rangle$ follows $XnXn > Xn0n + 0nXn > 0n0n$ because the larger typical photon transverse momentum $k_\perp \sim 1/\tilde{b}_\perp$ at smaller impact parameters strongly amplifies the $\cos 3\phi$ modulation.

\begin{figure}[tbp]
  \centering
  \includegraphics[width=0.48\linewidth]{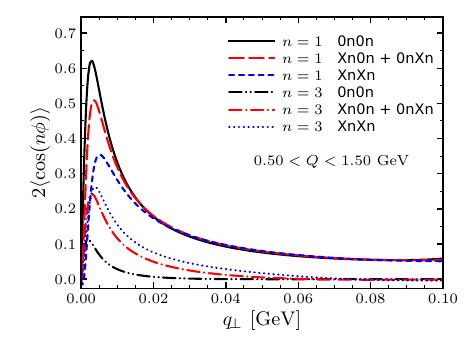}\hfill
  \includegraphics[width=0.48\linewidth]{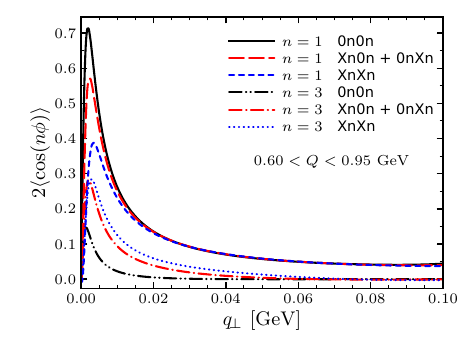}
  \caption{Pair transverse-momentum ($q_\perp$) dependence of the odd azimuthal asymmetries $2\langle\cos\phi\rangle$ and $2\langle\cos 3\phi\rangle$ in ultraperipheral $\mathrm{Pb} + \mathrm{Pb}$ collisions at $\sqrt{s_{\mathrm{NN}}} = 5.36~\mathrm{TeV}$, integrated over the broad invariant-mass window $0.50 < Q < 1.50~\mathrm{GeV}$ (left) and the $\rho^0$-dominated window $0.60 < Q < 0.95~\mathrm{GeV}$ (right), with $|y_1|, |y_2| < 0.545$ and $P_\perp > 0.20~\mathrm{GeV}$.}
  \label{f.qperp}
\end{figure}

Figure~\ref{f.qperp} shows the $q_\perp$ dependence of $2\langle\cos\phi\rangle$ and $2\langle\cos 3\phi\rangle$ in the broad invariant-mass window $0.50 < Q < 1.50~\mathrm{GeV}$ (left) and the $\rho^0$-dominated window $0.60 < Q < 0.95~\mathrm{GeV}$ (right). In both intervals, the coherent $\rho^0$ spectrum peaks near $q_\perp \simeq 40~\mathrm{MeV}$ and is strongly suppressed as $q_\perp \to 0$ by destructive interference between the two photon sources in \eref{rhofull}~\cite{Klein:1999gv,STAR:2008llz}, whereas the two-photon fusion channel is unaffected by this interference. Consequently, the electromagnetic and photonuclear amplitudes become comparable around $q_\perp \simeq 1$--$5~\mathrm{MeV}$, generating a sharp low-$q_\perp$ enhancement in both odd harmonics: for example, $2\langle\cos\phi\rangle$ reaches $0.62$ in the broad window and $0.71$ in the $\rho^0$ window for the $0n0n$ class, while $2\langle\cos 3\phi\rangle$ peaks near $0.26$--$0.28$ in the $XnXn$ class. Toward larger $q_\perp$, $2\langle\cos\phi\rangle$ decreases smoothly to roughly $0.04$--$0.06$ at $q_\perp = 0.10~\mathrm{GeV}$, whereas $2\langle\cos 3\phi\rangle$ drops more rapidly and nearly vanishes above $0.08~\mathrm{GeV}$. In the $q_\perp$ spectra, the opposite ordering of the three neutron classes for the two harmonics persists.

\begin{figure}[tbp]
  \centering
  \includegraphics[width=0.98\linewidth]{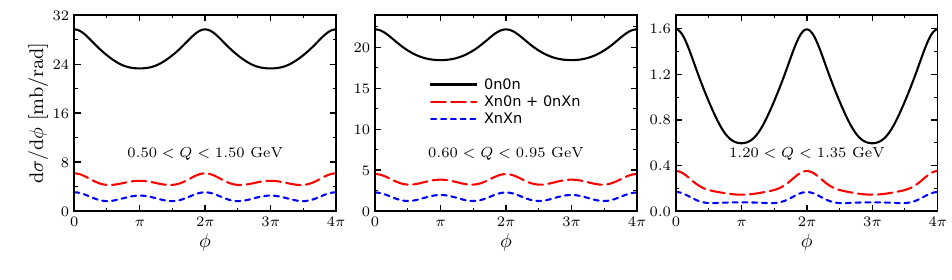}
  \caption{Differential cross sections $\dd\sigma/\dd\phi$ (including all even and odd harmonics through $n = 4$) over $0 \le \phi \le 4\pi$ in ultraperipheral $\mathrm{Pb} + \mathrm{Pb}$ collisions at $\sqrt{s_{\mathrm{NN}}} = 5.36~\mathrm{TeV}$, integrated over $0 < q_\perp < 0.10~\mathrm{GeV}$ with $|y_1|, |y_2| < 0.545$ and $P_\perp > 0.20~\mathrm{GeV}$, in three invariant-mass windows: $0.50 < Q < 1.50~\mathrm{GeV}$ (left), $0.60 < Q < 0.95~\mathrm{GeV}$ (middle), and $1.20 < Q < 1.35~\mathrm{GeV}$ (right).}
  \label{f.phi}
\end{figure}

To visualize the azimuthal modulation directly, \fref{phi} shows the differential cross section $\dd\sigma/\dd\phi$ (including both even and odd harmonics through $n = 4$, plotted over $0 \le \phi \le 4\pi$) integrated over $0 < q_\perp < 0.10~\mathrm{GeV}$ in three representative mass windows. In the $0n0n$ class, where the photonuclear $\cos 2\phi$ modulation is weak, the distributions are dominated by the $\cos\phi$ component with maxima at $\phi = 0, 2\pi$ and minima at $\phi = \pi, 3\pi$; this modulation is especially strong in the $f_2(1270)$ window, where the peak-to-valley ratio approaches $3$. In the $Xn0n + 0nXn$ and $XnXn$ classes, the stronger photonuclear $\cos 2\phi$ asymmetry at smaller impact parameters produces clear secondary peaks at $\phi = \pi, 3\pi$ in the broad and $\rho^0$ windows, whereas in the $f_2(1270)$ window the enhanced odd harmonics arising from interference largely offset $\cos 2\phi$ and flatten the region around $\phi = \pi, 3\pi$.

\begin{figure}[tbp]
  \centering
  \includegraphics[width=0.48\linewidth]{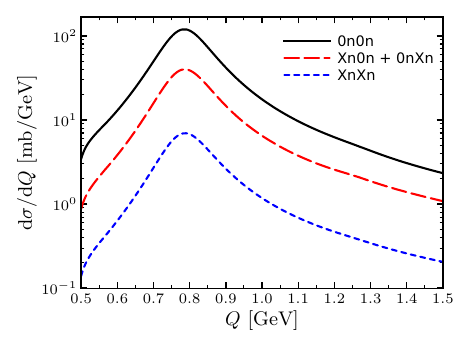}\hfill
  \includegraphics[width=0.48\linewidth]{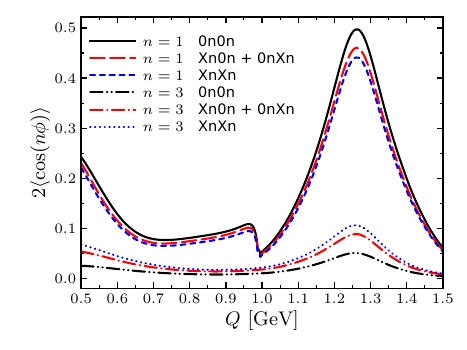}
  \caption{Invariant-mass dependence of the differential cross section $\dd\sigma/\dd Q$ (left) and the odd azimuthal asymmetries $2\langle\cos\phi\rangle$ and $2\langle\cos 3\phi\rangle$ (right) for exclusive $\pi^+\pi^-$ production in ultraperipheral $\mathrm{Au} + \mathrm{Au}$ collisions at $\sqrt{s_{\mathrm{NN}}} = 200~\mathrm{GeV}$, integrated over $0 < q_\perp < 0.10~\mathrm{GeV}$ with $|y_1|, |y_2| < 0.545$ and $P_\perp > 0.20~\mathrm{GeV}$.}
  \label{f.mass-rhic}
\end{figure}

\begin{figure}[tbp]
  \centering
  \includegraphics[width=0.48\linewidth]{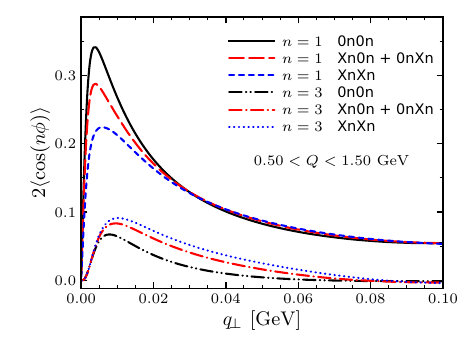}\hfill
  \includegraphics[width=0.48\linewidth]{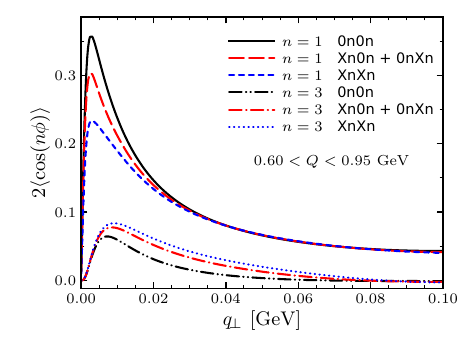}
  \caption{Pair transverse-momentum ($q_\perp$) dependence of the odd azimuthal asymmetries $2\langle\cos\phi\rangle$ and $2\langle\cos 3\phi\rangle$ in ultraperipheral $\mathrm{Au} + \mathrm{Au}$ collisions at $\sqrt{s_{\mathrm{NN}}} = 200~\mathrm{GeV}$, integrated over the broad invariant-mass window $0.50 < Q < 1.50~\mathrm{GeV}$ (left) and the $\rho^0$-dominated window $0.60 < Q < 0.95~\mathrm{GeV}$ (right), with $|y_1|, |y_2| < 0.545$ and $P_\perp > 0.20~\mathrm{GeV}$.}
  \label{f.qperp-rhic}
\end{figure}

We also present the corresponding predictions for ultraperipheral $\mathrm{Au} + \mathrm{Au}$ collisions at $\sqrt{s_{\mathrm{NN}}} = 200~\mathrm{GeV}$ under the same kinematic selections in \frefs{mass-rhic}{qperp-rhic}. Overall, the predictions for RHIC show similar qualitative features to those for the LHC. In \fref{mass-rhic}, the mass spectrum $\dd\sigma/\dd Q$ peaks near $Q \simeq 0.79~\mathrm{GeV}$ with smaller differential cross sections, while the odd asymmetries display the same resonance signatures: $2\langle\cos\phi\rangle$ lies around $0.07$--$0.08$ at the $\rho^0$ peak, develops a sharp $f_0(980)$ dip near $Q \simeq 1.0~\mathrm{GeV}$ that is absent in $2\langle\cos 3\phi\rangle$, and rises to a clear $f_2(1270)$ peak near $Q \simeq 1.26~\mathrm{GeV}$ (reaching $0.50$ in $0n0n$, with $2\langle\cos 3\phi\rangle$ reaching $0.11$ in $XnXn$), with the same ordering of the neutron classes as at the LHC. A notable energy-dependent effect is that the smaller Lorentz factor at RHIC increases the longitudinal momentum scale $x m_p$, suppressing contributions from very large impact parameters; as a result, $2\langle\cos 3\phi\rangle$ in the $0n0n$ class is substantially larger than at the LHC (reaching $0.051$ at the $f_2(1270)$ peak), narrowing the spread among neutron classes.

The same behavior is seen in the $q_\perp$ dependence in \fref{qperp-rhic}. The low-$q_\perp$ enhancement arising from the destructive interference in coherent $\rho^0$ photoproduction persists in both mass windows, though the peaks are smaller and broader than at the LHC---for example, $2\langle\cos\phi\rangle$ reaches $0.34$--$0.36$ for $0n0n$---reflecting the suppression of the photon flux at very small $k_\perp$ by the larger value of $x m_p$.

\section{Summary}
\label{s.summary}

We have presented a unified helicity-based description of the odd azimuthal asymmetries $2\langle\cos\phi\rangle$ and $2\langle\cos 3\phi\rangle$ in exclusive $\pi^+\pi^-$ production in ultraperipheral heavy-ion collisions, arising from the interference between the $C$-even two-photon fusion channel $\gamma + \gamma \to \pi^+ + \pi^-$ and the coherent photonuclear channel $\gamma + A \to \rho^0 + A \to \pi^+ + \pi^- + A$, which yields a $C$-odd $\pi^+\pi^-$ system. The two-photon subprocess is formulated with the complex $S$- and $D$-wave helicity amplitudes of Dai and Pennington, supplemented by Born higher partial waves, while coherent $\rho^0$ photoproduction is treated in the joint impact-parameter and TMD framework with $s$-channel helicity conservation. Because the coherent $\rho^0$ channel dominates the yield near the resonance and carries a well-constrained Breit--Wigner phase structure, the odd harmonics provide a practical probe of the magnitude and phase of the $\gamma + \gamma \to \pi^+ + \pi^-$ helicity amplitudes. Helicity selection rules further imply that $\cos\phi$ receives contributions from both $\mathcal{M}_{++}$ and $\mathcal{M}_{+-}$, whereas $\cos 3\phi$ isolates $\mathcal{M}_{+-}$ in the numerator of $2\langle\cos 3\phi\rangle$ and is therefore particularly sensitive to the tensor $f_2(1270)$ resonance.

Numerical predictions were obtained for ultraperipheral $\mathrm{Pb} + \mathrm{Pb}$ collisions at $\sqrt{s_{\mathrm{NN}}} = 5.36~\mathrm{TeV}$ and $\mathrm{Au} + \mathrm{Au}$ collisions at $\sqrt{s_{\mathrm{NN}}} = 200~\mathrm{GeV}$, classified by forward-neutron emission. At both collision energies, the odd asymmetries are suppressed near the $\rho^0$ peak, where coherent photoproduction dominates the cross section. The resonance structure of the two-photon amplitudes gives rise to a sharp dip in $2\langle\cos\phi\rangle$ alone near $f_0(980)$ and a clear enhancement of both harmonics around $f_2(1270)$, accompanied by a reversed ordering of the $0n0n$, $Xn0n + 0nXn$, and $XnXn$ classes between $\cos\phi$ and $\cos 3\phi$. At small pair transverse momentum, destructive interference between the two photon sources suppresses the $\rho^0$ contribution to the denominator and generates a pronounced low-$q_\perp$ rise of the odd asymmetries, while the $\phi$ distributions make the interference contribution directly visible. The same qualitative pattern persists at RHIC, with smaller low-$q_\perp$ peaks and a smaller difference among the three neutron classes for $\cos 3\phi$, reflecting the larger longitudinal momentum scale $x m_p$ at the lower beam energy.

These results show that precision measurements of odd azimuthal asymmetries in ultraperipheral collisions at RHIC and the LHC can quantitatively test the helicity amplitudes of $\gamma + \gamma \to \pi^+ + \pi^-$ in a nuclear environment. Future comparisons with high-statistics data will benefit from improving the photonuclear description by including the real part of the dipole-nucleus amplitude, nonresonant direct $\pi^+\pi^-$ photoproduction~\cite{Soding:1965nh}, and higher vector excitations~\cite{ALICE:2024fourpi,LHCb:2025rho}. More precise experimental determinations of the nuclear-breakup probabilities relating forward-neutron classes to the impact-parameter distribution will also be valuable.

\acknowledgments
The author thanks Jian Zhou for valuable discussions, and Ling-Yun Dai for providing the numerical $\gamma\gamma\to\pi^+\pi^-$ partial-wave amplitudes of Ref.~\cite{Dai:2014zta}.
This work was supported by the National Natural Science Foundation of China under Grant No.~12475084, and by the Shandong Province Natural Science Foundation under Grant No.~ZR2024MA012.

\end{document}